# Pondering the Future of Chemical Research Amid the Wider Adoption of Artificial Intelligence Technologies

Daniil A. Boiko,[a] Mikhail V. Polynski*[b]

[a] Dr. Daniil A. Boiko
Department of Chemical Engineering
Carnegie Mellon University
Pittsburgh, PA, USA

[b] Dr. Mikhail V. Polynski
Department of Chemical and Biomolecular Engineering
National University of Singapore
E5 Engineering Drive 4, Singapore 117585
E-mail: mvp@nus.edu.sg

**Abstract:** The rapid adoption of artificial intelligence and machine learning in chemistry coincides with mounting structural pressures on academic research, including funding constraints, talent competition, and changing attitudes toward scientific careers. In this Perspective, we argue that this combination of trends may reshape how and by whom chemical knowledge is produced, rather than simply increase research productivity. We discuss recent developments in the automation of experimentation and self-driving labs, ML-based modeling and digital twins, and the use of large language models for literature search, manuscript preparation, and review, and place them against the current financial and social pressures on universities. We outline these trends in the hope of softening the transition for the chemical research community and urging researchers, institutions, and funders to make their research ecosystems more resilient. Finally, we discuss possible shifts in the composition and structure of research groups and in the balance between universities, industry, and government laboratories, raising the central question: who will produce chemical knowledge in the research landscape changed by the wider adoption of artificial intelligence technologies?

## Introduction

The current perception of artificial intelligence (AI) and machine learning (ML) technologies is generally positive among practitioners of AI-assisted chemical research.[1] Although a degree of publication bias toward favorable outcomes likely contributes to excessive optimism, recent advances in various branches of chemistry (such as medicinal chemistry and drug discovery, reaction prediction and synthesis planning, catalysis, electrochemical energy conversion, materials discovery, and many others) strengthen the view that scientific progress continues unabated, with or without AI support. Yet simultaneously, ongoing political and economic developments cast uncertainty over the future of academic research, specifically research conducted at universities, due to funding cuts,[2] political instability,[3] declining public trust in science and scientists,[4] and intensifying global competition for talent.[5] At the same time, AI advancements have already started to affect the labor market in many areas, traditionally requiring extensive education, such as software engineering.[6]

We take a somewhat unconventional stance by posing the question: what if these are not transient trends but rather enduring conditions? While *future* societal and political developments are notoriously difficult to predict (and are outside our expertise), changes to *current* research practices brought about by AI and ML technologies are clearly observable and experienced daily by both authors. Therefore, in this Perspective, we offer a brief (and by no means exhaustive) analysis of how the increasing use of AI and ML, combined with present global circumstances, might generate a distinctive momentum that shapes the future trajectory of chemical research.

## Increasing Productivity and Efficiency of Research with AI

We believe that AI will have a significant effect on productivity and efficiency of research and consider three main prongs (**Figure 1**). The first one is physical experimentation and analysis of experimental results, where we see AI enabling increasing adoption of automation, reducing demand for physical work, and simplifying and streamlining data analysis. The second one is *in silico* experimentation, where AI promises the replacement of physical experimentation altogether, while also improving efficiency and accessibility of computational methods. Finally, the third prong is improvements in the research and publishing process, primarily enabled by large language models (LLMs).

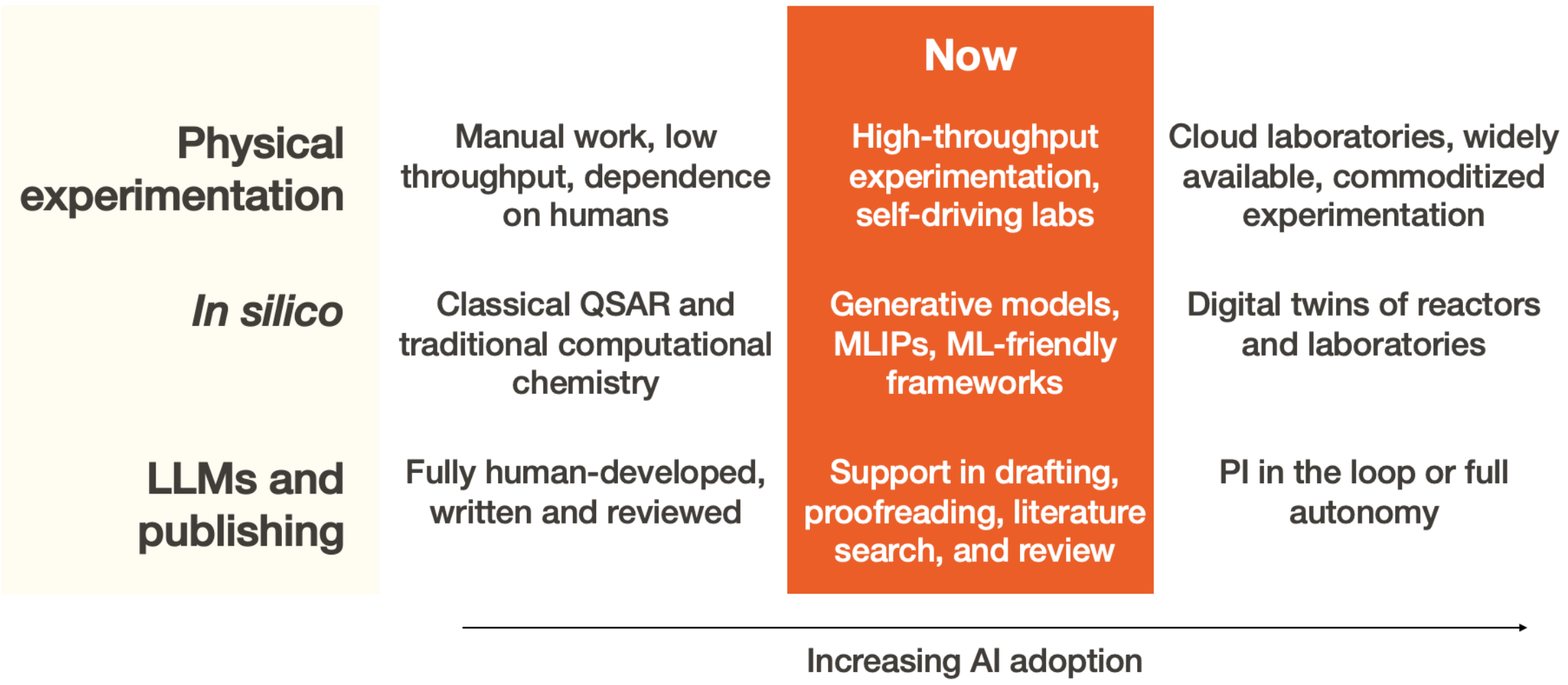

**Figure 1**. Increasing AI adoption leads to significant changes in physical experimentation, *in silico* work, and the overall research process.

## Physical Experimentation and Data Analysis

Many research fields in physical and life sciences rely strongly on experimental research. For example, in organic chemistry, the vast majority of publications focuses on the development of new experimental methods, better ways to synthesize existing compounds, or developing new ones. However, over decades of work, the experimental setups hardly evolved, becoming a bottleneck for discovery in these fields.

Laboratory automation emerged as a field focusing on automating these experiments, with initial focus on drug discovery-related work in industry laboratories, where quite large investments at the time could be easily justified and had somewhat clear economic value. In academia, only extremely well-funded groups and institutions had an opportunity to implement such platforms due to prohibitively high price: a single liquid handler could cost hundreds of thousands of dollars, while an entire experimental screening setup could cost tens of millions of dollars.

This recently started to change due to four reasons: hardware costs went down with emergence of players who offer similar equipment for an order of magnitude lower price,[7] more investment was poured into automating science, perception of automation in academia started to change with development of more successful examples of application of automation methods, and, most critically, it became more accessible with the developments in AI. The last reason is the key remaining piece — from designing new experiments, performing optimization, or even just helping with the development of protocols, AI reduces the barrier to entry and enables new workflows.

It is important to stress that, unlike general-purpose robotics, research laboratories usually have a controlled environment, where it is considerably easier to implement automation systems. As an example, the ANSI/SLAS microplate format is pretty much universally adopted across the entire industry. Therefore, research environments are positioned uniquely well to increase this adoption.

On the automation side, this change manifested itself in three main types of automation platforms: single-unit connected laboratories that represent a work cell capable of performing narrowly scoped experiments, platforms combining multiple work cells to perform broadly similar tasks, and cloud laboratories, having a large scope of possible experiments, diverse hardware, and high overall throughput. All these are relying on automated equipment to perform experiments, but it does not mean that absolutely everything must be automated. For example, one would still need to load reagents and materials in the first option, while cloud laboratories often require entry-level technical staff to move materials between different instruments and perform hard-to-automate manual actions. Integration of these platforms with machine-learning workflows led to the rise of self-driving labs.[8,9]

There are three main benefits of such platforms. First, experimental throughput gets increased significantly through automation.[10] For example, instead of optimizing reaction conditions one experiment at a time by hand, one can now set up 96, 384, or even 1536[11] experiments on a single plate at once.[12] This also lets researchers test ideas much faster. Second, automation substantially increases the reproducibility of experimentation. One could imagine a future where each publication contains a protocol as code or in any other format, so the experiment can be reproduced elsewhere. Equipment standardization will be critical to enable this change. Third, as many of these systems are either already or can be easily operated remotely, it provides access to people from organizations that do not have these capabilities in-house, making scientific research more accessible to the broader community.[13] Long term, this will lead to a significant reduction in the need for manual labor in research.

While we can execute experiments in an automated way and therefore can acquire data and results of corresponding experiments, the data needs to be analyzed as well. Depending on the method, it can be quite complex — for example, analysis of NMR spectra requires extensive chemistry education and understanding of the method. Despite the complexity, the tasks of forward or inverse analysis of NMR,[14] IR,[15] and MS[16,17] data have seen strong progress.

These systems already have a tangible impact on respective scientific fields. For example, in chemistry, they enabled targeted synthesis of organic[18] and inorganic compounds, autonomous optimization of reaction conditions in both inorganic[19] and organic chemistry,[20] and discovery of new reactions[21] and materials.[22]

Finally, the authors believe that the primary constraints are on the investment and integration side of things, rather than fundamental technical validation. Even though there is still much work to be done to achieve higher levels of autonomy,[23] the path there does not seem to require any step changes in either the capabilities of physical automation systems or AI developments, controlling them.

## Replacement of Physical Experimentation and Its Benefits

Fundamental, although rather obvious to any chemist, correlation between chemical, crystal, supramolecular, and nanoscale structure and compound or material properties makes the application of ML in chemistry for predicting properties from structure almost natural, while the advent of generative AI makes solving the inverse task (identifying compounds for target properties) more straightforward, which already impacts critical industries in the world economy. The history of QSAR/QSPR in chemistry spans several decades,[24] and we can firmly say that chemists did machine learning long before it became mainstream. The search for correlations between chemical and biological properties and molecular structure has paid off, as successful examples of drug discovery using classical QSAR/QSPR are well-known.[25] In the “new era” of the last decade, research teams report new bioactive compounds,[26,27] while pharmaceutical companies report positive clinical trial outcomes for drug candidates designed with generative AI.[28,29] This decades-long use of AI/ML in drug discovery and pharmaceutical R&D is well explained by the structure of the well-known drug discovery funnel, which creates a strong incentive to reduce the cost of exploring the initial levels of the funnel and to make candidate selection more precise, when thousands to tens of thousands of compounds may be evaluated as potential active pharmaceutical ingredients, while recent analyses place the mean cost of bringing a single new drug to market on the order of billions USD.[30,31]

Technological progress has increased our reliance on the discovery and application of new materials, and the demand for new materials continues to grow steadily. Global primary materials use is already close to 90 Gt per year and is projected to reach about 167 Gt by 2060,[32] while bringing a single advanced energy material (for batteries, photovoltaics, or polymers) from discovery to commercialization typically takes around 15-20 years and up to 100 million USD,[33,34] which motivates AI- and ML-driven materials discovery platforms that explicitly target reductions in both time-to-market and development cost. Accordingly, successes in materials discovery, development, and optimization enabled by extensive data analysis and machine learning have been reported.[35]

The fundamental correlation between structure and properties can lead to material and personnel cost reduction in many ways. In biotechnology and materials production industries, progress in computational hardware, numerical methods, and AI has made accessible digital twins of chemical reactors and process plants, entire production facilities and research laboratories,[36–38] and even objects such as biological cells.[39] In these cases, digital twins are explicitly proposed as a way to shift large parts of design, optimization, and troubleshooting from physical experimentation to *in silico* modeling, thereby shortening development timelines and reducing costs. Recent analyses of life science R&D organizations report a strong and growing demand for AI and machine learning skills in pharmaceutical and biotech companies, where such profiles are among the most contested categories in R&D hiring,[40] whereas in academia, a deeper application and integration of AI-based methods in various fields of chemistry would previously have required hiring specialists with explicit AI training. However, user-friendly ML frameworks[41] continue to expand accessibility and adoption of these methods and technologies in catalysis, organic synthesis, drug discovery, materials science, and other fields, so that many tasks that once required dedicated AI experts can now be carried out by existing personnel, while rational design strategies based on these tools help to reduce overall costs.

## More Efficient and Accessible Computational Chemistry Methodologies

Computational chemistry methods are becoming more and more accessible to wider cohorts of chemical researchers compared with the era when quantum chemistry and molecular dynamics software were distributed as source code and often required local code fine-tuning for specific purposes or hardware architectures. At the same time, the availability of Python libraries and workflow frameworks such as ASE,[42] post-processing tools such as Shermo[43] and GoodVibes,[44] and ML-oriented descriptor and workflow tools such as MORFEUS and ROBERT[45,46] allows researchers to automate computational studies on top of existing electronic structure codes, although this still requires some familiarity with scripting languages. On top of that, LLM-assisted “vibe coding” greatly decreases the level of programming expertise required. All this, combined with the long-term decrease in the cost per floating point operation,[47] has created a situation in which progressively fewer specialist hard skills are needed to solve computational chemistry tasks that are more elaborate and more demanding in terms of computational resources.

One class of ML/AI-based tools that provides leverage for this transformation is machine learning interatomic potentials (MLIPs). MLIPs such as MACE,[48] integrated with platforms such as ASE-compatible calculators, are designed to offer alternatives to traditional quantum chemical (QC) methods in predicting molecular, supramolecular, and crystalline geometries, the energetics of chemical processes, reactivity, and related properties. While fine-tuning of MLIPs is often necessary to achieve high reliability,[48] recent developments in training or fine-tuning workflows[49–51] have allowed developers to match, and in some cases surpass, the accuracy of standard DFT calculations.[52] At the same time, current MLIP methodologies are by no means a substitute for QC methods, because they do not provide direct access to the electronic structure and associated properties, and their predictions remain tied to the domain of the training data, while computationally efficient and accurate QC alternatives are also being developed.[53] Still, the wider availability of automation, MLIPs, further amplified by LLM-assisted vibe coding, makes such a toolbox more accessible to chemistry specialists, reduces dependence on computational chemistry experts and on conventional QC software, enabling simulations of larger and more realistic systems and moving toward predictive, quantitatively valid digital twins of experimental systems.

## Entire Process: The Role of Large Language Models

LLMs are already used as a tool to solve tasks related to academic publishing with growing frequency, and they will almost certainly shape academic publishing on both sides, that of publishers and of researchers. Their built-in ability to assist researchers, with non-native English speakers benefiting from this functionality more,[54] in proofreading manuscripts (**Figure 2**) makes LLMs a powerful, “irresistible,” instrument for researchers, and we expect this utility only to grow as a legitimate use of such instruments.

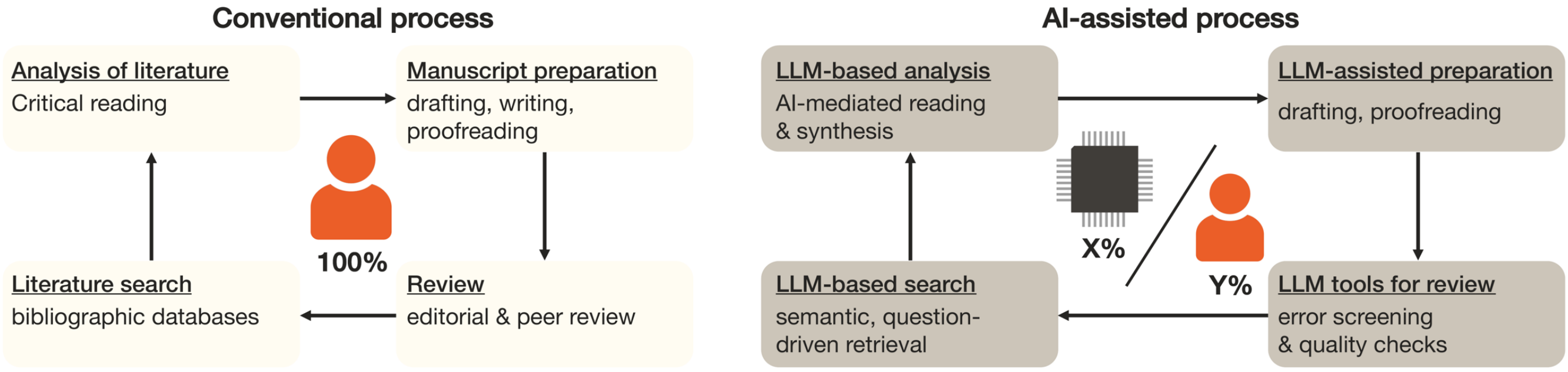

**Figure 2**. Schematic comparison of conventional and AI-assisted processes of scientific publishing and working with manuscripts. In the AI-assisted process (right), LLMs contribute to all the tasks, while the balance between AI (X%) and human input (Y%) is yet to be defined (and it may diminish over time in favor of AI systems).

Increasingly, LLMs are combined with a set of external tools through function-calling capabilities. This makes LLMs capable of retrieving external information sources, operating in the environment, and doing other tasks before providing the final answer. In particular, the web search capability of current agentic LLM systems (**Figure 2**), when coupled with text analysis, makes them a superior tool for literature search, its analysis, and tailored retrieval of contextually relevant information. Hence, if a full article text is accessible to LLMs, interested readers can locate text that answers their specific questions and supports or refutes the claims under discussion, so we expect LLM-driven literature search to become dominant. We suggest that academic publishers analyze referrer data and URL query strings (for example, UTM source parameters) that lead users to their web pages, publish statistics, and take appropriate action.

Such action is needed because *any text that is not visible to LLMs performing the search, given their widespread adoption, will likely become invisible to the research community of the future.* Accordingly, the necessity for open access research may become not only ethical but also commercial if a publisher wants to stay competitive. In this sense, we see LLMs as tools that transform both the productivity of researchers and the approaches and policies of publishers.

However, the ability of LLMs to critically analyze texts and data and to ideate (or imitate ideation, as some might say) creates modes of use that some may regard as ethically borderline, and further ethical debate is therefore to be expected. The use of LLMs in peer review is growing,[54] despite being explicitly prohibited by the policies of many publishers. At the same time, first efforts and proposals to employ LLM-based systems as automated reviewers (**Figure 2**) that scan manuscripts for errors and inconsistencies have appeared,[55–57] which is timely, given the overload of qualified researchers receiving review requests.[58] Given the steadily improving performance of LLMs in solving analytic tasks,[59] agentic AI systems are expected to solve tasks such as text and analysis generation based on obtained data with increasing accuracy.

Given that, a future in which academic articles are largely generated, reviewed, searched, and ultimately “read” (that is, processed) by AIs appears quite probable (leaving open the question of where the human remains in the loop; **Figure 2**), and the community is advised to prepare for this situation. This future is already being discussed, although so far mostly in social media posts by researchers.[60,61] This picture raises another important concern: dialogues with AI-powered writing assistants may be used by provider corporations to train subsequent AI models, resulting in even more advanced scientific text generation capabilities and a further diminishing role for the human in the loop. Therefore, the process on both sides, that of the publisher and the researcher, can be expected to undergo profound changes.

However, it does not stop here; instead, over the past two years, we observed early signs of significant changes in how research is done in its entirety. It relates to the fact that while analyzing and describing results are indispensable parts of the research process, the process starts with upstream tasks of hypothesis generation and data collection, which attracted significant attention from researchers. A number of groups work explicitly on AI-driven hypothesis generation. For example, an agentic system called Kosmos[62] is designed to operate on existing datasets and perform iterative cycles of literature search, data analysis, and hypothesis generation. It is important to note that these advancements are still incremental, and we have yet to see a significant LLM-hypothesized discovery.

Much more limited work was done on interfacing LLMs with actual research hardware, thereby closing a full discovery loop. For example, the Coscientist[63] platform is capable of directly controlling liquid handlers and cloud lab equipment to perform chemical experiments. Similarly, ChemCrow[64] and LLM-RDF[65] have done work on automating chemical synthesis. In these works, LLMs usually have access to a set of tools (often through code or some standardized representation[66]) to perform these experiments. One of the key challenges in implementing such platforms is not only ensuring reliable execution and result transfer, but rather understanding what level of granularity tools for agentic platforms should provide.[67] For example, while an LLM can easily write code to control a liquid handler to perform PCR experiments, it is unclear if just a high-level tool would be preferred over that. Despite the nascent nature of these approaches, the ability of LLMs to close the discovery loop can result in significant acceleration of scientific research in the future.

## What Comes Next if Challenges Persist Alongside Advances in AI?

The wider adoption of AI technologies, which leads to increased efficiency and decreased costs of research, is coupled with reported economic challenges faced by academia in some regions of the world. There are recent reports on research funding cuts in the US, UK, and Europe.[68–71] In addition to that, universities express worries associated with increased costs of hiring foreign talent,[72] while global competition for talent is present,[73] and both anecdotal[74] and scholarly[75] accounts describe discontent or challenges associated with pursuing a degree. At the same time, the competition for research funding, for example, in the EU, is growing tremendously and is portrayed as academic research becoming too competitive.[76] Accordingly, persistent financial constraints might reduce the recruitment and retention of graduate students and postdoctoral researchers.

At the same time, although adopting an extensive AI/ML infrastructure will incur high upfront costs and resource investment, it can still lead to increased productivity. Such changes can profoundly reshape academic structures, significantly altering the composition and operational models of chemistry departments. At the entry level, given these financial constraints coupled with increased productivity, doctoral education could again become an educational experience rather than an employment-apprenticeship. However, at a higher and more systemic level, broader AI adoption could fundamentally reshape academic workforce structures (**Figure 3**). The still common structure of a research group or laboratory, with a “permanent” (tenure-track) researcher as the PI leading numerous “non-permanent” (postdoctoral) researchers and students in a publicly or privately funded project (**Figure 3**a), can likely be substituted by a PI-led group with far fewer “non-permanent” researchers and students strengthened by (agentic) AI tools such as LLMs and self-driving laboratory hardware (**Figure 3**b).

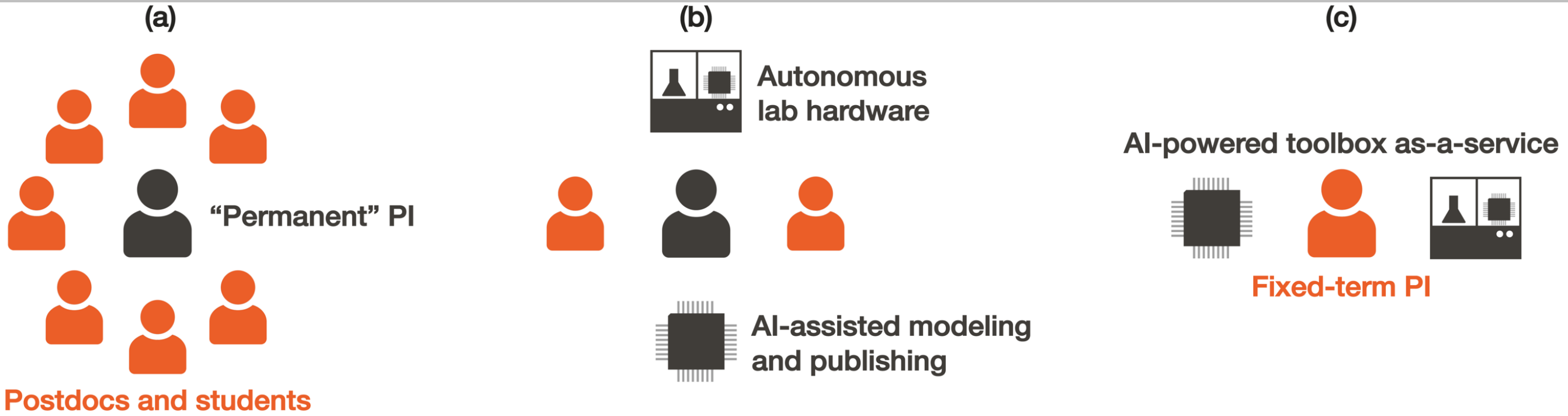

**Figure 3**. Possible future structures of academic research units under persistent financial constraints and widespread AI adoption. (a) Conventional laboratory with a “permanent” (tenure-track) PI and multiple postdoctoral researchers and students. (b) PI-led group with fewer “non-permanent” researchers, whose work is supported by AI-driven tools. (c) Extreme scenario in which a single fixed-term PI utilizes an AI-powered toolbox as a service, with minimal or no additional staff.

Taken to the extreme, for example, if funding cuts prevent hiring tenure-track researchers and AI tools become “commodified,” this development may even lead to the research unit structure shown in **Figure 3**c. In such a scenario, agentic AI based on LLMs and self-driving laboratory hardware becomes less expensive and less demanding to use. This unit structure does not involve a tenure-track PI (appointment of whom may be perceived as a heavy, prolonged “burden” on the budget) and involves minimal or no supporting employees. In experimental research, such a setting would require expenditures on equipment or self-driving laboratory hardware that are too burdensome for a single researcher. However, these tools may become a service if universities join the effort by providing self-driving lab facilities in an as-a-service model, thereby decreasing costs through centralization akin to the semiconductor industry. In computational chemistry, the implementation of the model in **Figure 3**c is already straightforward. The common underlying *modus operandi* is that a human determines the goals and objectives of research and “leads” AI-based tools in a research project, with the option in **Figure 3**b including a greater extent of inter-human interaction, and the option in **Figure 3**c representing the ultimate realization of this *modus*.

To keep the context global, it should be noted that increased funding (or commitments to increase it) is reported for academic research in Asia,[77–79] although there are reports of increased competition as well.[80] These increases seem to pay off, as many Asian universities currently rank among the research leaders.[81] Still, the *modus* in which a limited number of human researchers (**Figure 3**b), or even a single human researcher (**Figure 3**c), leads AI-based assistants and tools in research, if successful, may gain traction despite fewer funding constraints in academia in this region, or even because of them, given the relatively easier adoption made possible by fewer funding constraints.

In contrast to universities, industry and government research institutions may stay resilient to challenges and be better prepared for the future. Corporations such as Google, Meta, and other well-funded technology companies actively conduct cutting-edge scientific research, often resulting in significant breakthroughs.[82–86] Similarly, national laboratories and government-funded research centers are already structurally designed to maximize research productivity. This suggests that these organizations, by virtue of their greater financial resilience or structural orientation toward high research productivity, as well as sustained investment capacity, may take an increasingly central role in chemical knowledge production, with the *locus* of chemical research innovation shifting from universities toward industry and government research institutions.

AI-induced changes coincided with another trend of recent years — many key research tasks cannot be really accomplished within a single research group, collaboration, or even academic institution, instead they require a significant focus of a large group of people on a single problem. This trend manifested in such programs as NSF Centers for Chemical Innovation, where a group of PIs focuses on a much narrower field; examples include NSF Center for Computer-Assisted Synthesis or NSF Center for ChemoEnzymatic Synthesis. At its extreme, this turns into focused-research organizations (FROs) — non-profit institutions that look more like startups than traditional academic institutions, where tightly integrated teams work on narrow scientific challenges. FROs usually have very clear preset milestones, time constraints, and the outcome of the work cannot usually be immediately commercialized. With the increasing availability of research tools and the reduction of barriers for entry, one could imagine AI-enabled FROs, where significant scientific challenges are undertaken by a very small group of people.

## Conclusions and Outlook

The benefits of AI-driven automation in chemical research are already evident. First, we can expect substantial productivity gains and cost reductions in the long term, despite initial investment requirements, due to simplified integration and application of AI/ML methodologies and decreased reliance on human labor. Second, on the scientific publishing side, we can expect further proliferation of LLMs into all tasks related to the preparation of manuscripts and their review, into literature search, and finally, even the dominance of AI-assisted reading (for instance, “find me the key points in…, considering the context of…”), with the role of the human in the loop likely gradually decreasing. The visibility of full article texts to LLMs then becomes paramount: if research output is not visible to LLMs, it is unlikely to be visible to the research community. Taken together, we believe that these changes will be overarching and profound.

However, funding constraints (whether in the form of budget cuts or over-competition caused by funding stagnation) and social challenges (for example, difficult visa application processes and other barriers) may catalyze a shift in the ways chemical knowledge is produced. First, the structure of the research unit may change, with fewer people (or even single-researcher units), all extensively using AI-based tools. Second, these trends may catalyze a shift in chemical knowledge production away from traditional university settings toward entities such as high-tech corporations and government research institutions, either financially resilient or better suited to the new environment. This possibility raises a critical and somewhat unsettling question: who will be the primary producers of chemical knowledge in the future?

While the prospect of such a fundamental shift is indeed unsettling, historically, universities hosting tenure-track researcher-led teams of several to a couple of dozen “non-permanent” researchers working under a “permanent” PI have not always been central to knowledge production. Indeed, we know of the private philosophical schools of ancient Greece, the priest-scholars of ancient Egypt and Babylon, medieval European monastic scholars such as Hildegard von Bingen and Roger Bacon, court scholars and imperial academies of China, and the Abbasid House of Wisdom and later court-sponsored scholars across the medieval Islamic world. More recent examples include top secret research institutions in the Cold War era Soviet Union and the United States, and, currently, researchers employed by global technology corporations. Our account of these trends is by no means exhaustive, and thus we leave the question open: what will be the future of chemical research amid the wider adoption of artificial intelligence technologies?